\documentclass[10pt,conference, compsoc]{IEEEtran}
\IEEEoverridecommandlockouts

\usepackage[nocompress]{cite}
\usepackage[pdftex]{graphicx}
\graphicspath{{../pdf/}{../jpeg/}}
\DeclareGraphicsExtensions{.pdf,.jpeg,.png}
\usepackage{amsmath}
\usepackage{array}
\usepackage{url}
\usepackage[T1]{fontenc}
\usepackage[utf8]{inputenc}
\usepackage[english]{babel}
\usepackage{amsmath}
\usepackage{amsfonts}
\usepackage{amssymb}
\usepackage{mathtools}
\usepackage{braket}
\usepackage{amsthm}
\usepackage{pgfgantt}
\theoremstyle{definition}

\usepackage[inline, shortlabels]{enumitem}
\usepackage{caption}
\usepackage{cellspace}
\usepackage{makecell}
\usepackage{subcaption}
\usepackage{listings}
\usepackage{booktabs}
\usepackage[pdftex=true,hyperindex=true,colorlinks=false,hidelinks=false]{hyperref}
\usepackage{tabularx}
\usepackage[lined,boxed,algonl]{algorithm2e}
\usepackage{etex}
\usepackage{tikz}
\usetikzlibrary{arrows.meta,positioning,fit,backgrounds,matrix}
\usepackage{pgfplots}
\usepackage{placeins}
\usepackage[normalem]{ulem}

\usepackage{cite}

\numberwithin{equation}{section}
\numberwithin{theorem}{section}
\numberwithin{lemma}{section}
\numberwithin{definition}{section}

\definecolor{color1}{RGB}{0,0,90} 
\definecolor{color2}{RGB}{0,20,20} 

\usepackage{hyperref} 

\usepackage{cleveref}

\crefname{theorem}{Theorem}{Theorems}
\Crefname{theorem}{Theorem}{Theorems}
\crefname{thm}{Theorem}{Theorems}
\Crefname{thm}{Theorem}{Theorems}
\crefname{assump}{Assumption}{Assumptions}
\Crefname{assump}{Assumption}{Assumptions}
\crefname{problem}{Problem}{Problems}
\Crefname{problem}{Problem}{Problems}
\crefname{conjecture}{Conjecture}{Conjectures}
\Crefname{conjecture}{Conjecture}{Conjectures}
\crefname{proposition}{Proposition}{Propositions}
\Crefname{proposition}{Proposition}{Propositions}
\crefname{prop}{Proposition}{Propositions}
\Crefname{prop}{Proposition}{Propositions}
\crefname{cor}{Corollary}{Corollaries}
\Crefname{cor}{Corollary}{Corollaries}
\crefname{lem}{Lemma}{Lemmas}
\Crefname{lem}{Lemma}{Lemmas}
\theoremstyle{definition}
\crefname{definition}{Definition}{Definitions}
\Crefname{definition}{Definition}{Definitions}
\crefname{defn}{definition}{definitions}
\Crefname{defn}{Definition}{Definitions}
\crefname{remark}{Remark}{Remarks}
\Crefname{remark}{Remark}{Remarks}
\crefname{rmk}{Remark}{Remarks}
\Crefname{rmk}{Remark}{Remarks}
\crefname{example}{Example}{Examples}
\Crefname{example}{Example}{Examples}
\crefname{table}{Table}{Tables}
\Crefname{table}{Table}{Tables}
\crefname{align}{}{}
\Crefname{align}{}{}
\crefname{equation}{eq.}{eqs.}
\Crefname{equation}{Eq.}{Eqs.}
\crefname{step}{Step}{Steps}
\Crefname{step}{Step}{Steps}
\crefname{protocol}{protocol}{protocols}
\Crefname{protocol}{Protocol}{Protocols}
\crefname{algorithm}{algorithm}{algorithms}
\Crefname{algorithm}{Algorithm}{Algorithms}

\usepackage{pgfplots}
\pgfplotsset{compat=1.18}

\definecolor{cbblue}{RGB}{0,114,178}
\definecolor{cborange}{RGB}{213,94,0}
\definecolor{cbgreen}{RGB}{0,158,115}
\definecolor{cbpurple}{RGB}{204,121,167}
\definecolor{cbsky}{RGB}{86,180,233}

\pgfplotscreateplotcyclelist{cbcycle}{%
  {cbblue,   mark=*}, %
  {cborange, mark=square*}, %
  {cbgreen,  mark=triangle*}, %
  {cbpurple, mark=diamond*}, %
  {cbsky,    mark=pentagon*}%
}

\pgfplotsset{
  conferenceplot/.style={
    width=\columnwidth,
    height=0.68\columnwidth,
    scale only axis,
    axis line style={line width=0.5pt, draw=black!70},
    tick align=outside,
    tick style={line width=0.5pt, draw=black!70},
    major tick length=2.5pt,
    grid=major,
    grid style={line width=0.3pt, draw=black!12},
    label style={font=\small},
    tick label style={font=\footnotesize},
    legend style={
      font=\footnotesize,
      draw=none, fill=none,
      cells={anchor=west},
      /tikz/every even column/.append style={column sep=6pt},
    },
    legend cell align=left,
    cycle list name=cbcycle,
    every axis plot/.append style={line width=1.5pt, mark size=0.0pt,
                                   mark options={solid, fill opacity=1}},
    enlarge x limits=0.03,
    enlarge y limits=0.05,
  }
}

\begin{document}
\pagestyle{plain}

\title{
    Long-distance secure communication in a peer-to-peer \\
    network integrating heterogeneous QKD links and DSKE  
}
\hypersetup{
    hidelinks,colorlinks,breaklinks=true,urlcolor=color2,citecolor=color1,linkcolor=color1,bookmarksopen=false,
    pdftitle={Long-distance secure communication in a peer-to-peer network using multi-node QKD and DSKE},
    pdfauthor={Johannsson, Mandil, Abraham, Jin, Lin, Lo, Qian, Verma, ...}
}

\author{
    \IEEEauthorblockN{
        Jacob Johannsson\IEEEauthorrefmark{1}\IEEEauthorrefmark{2}\IEEEauthorrefmark{12},
        Reem Mandil\IEEEauthorrefmark{3}\IEEEauthorrefmark{11},
        Taleen Abraham\IEEEauthorrefmark{1}\IEEEauthorrefmark{13},
        Jie Lin\IEEEauthorrefmark{1}\IEEEauthorrefmark{14},
        Yen-An Shih\IEEEauthorrefmark{2}\IEEEauthorrefmark{7}\IEEEauthorrefmark{18},
        Abhay Verma\IEEEauthorrefmark{2}\IEEEauthorrefmark{12},
    }
    \IEEEauthorblockN{
        Jeongwan Jin\IEEEauthorrefmark{4}\IEEEauthorrefmark{15},
        Hoi-Kwong Lo\IEEEauthorrefmark{5}\IEEEauthorrefmark{6}\IEEEauthorrefmark{2}\IEEEauthorrefmark{1}\IEEEauthorrefmark{16},
        Li Qian\IEEEauthorrefmark{2}\IEEEauthorrefmark{17}
    }
    \\
    
    \IEEEauthorblockA{
        \IEEEauthorrefmark{1}Quantum Bridge Technologies Inc., 2 Carlton Street, \#1811, Toronto, ON, Canada
    }
    \IEEEauthorblockA{
        \IEEEauthorrefmark{2}Department of Electrical and Computer Engineering, University of Toronto, 10 King’s College Road, \\
        Toronto, ON, Canada 
    }
    \IEEEauthorblockA{
        \IEEEauthorrefmark{3}Department of Physics, University of Toronto, 60 St. George Street, Toronto, ON, Canada
    }
    \IEEEauthorblockA{
        \IEEEauthorrefmark{4}Metrology Research Centre, National Research Council Canada, Building M-36, \\
        1200 Montreal Road, Ottawa, ON, Canada 
    }
    \IEEEauthorblockA{
        \IEEEauthorrefmark{5}Department of Physics, National University of Singapore, 2 Science Drive 3, \\ 
        Singapore 117551, Singapore
    }
    \IEEEauthorblockA{
        \IEEEauthorrefmark{6}Centre for Quantum Technologies, National University of Singapore, 3 Science Drive 2, \\ 
        117543, Singapore
    }
    \IEEEauthorblockA{
        \IEEEauthorrefmark{7}Department of Physics and Center for Quantum Science and Technology, National Tsing Hua University, \\
        Hsinchu 300, Taiwan
    }

    \IEEEauthorblockA{
        \{
            \IEEEauthorrefmark{10}jacob.johannsson,
            \IEEEauthorrefmark{11}reem.mandil,
            \IEEEauthorrefmark{12}abhay.verma
        \}@mail.utoronto.ca,
    }
    \IEEEauthorblockA{
        \{
            \IEEEauthorrefmark{13}taleen.abraham,
            \IEEEauthorrefmark{14}jie.lin
        \}@quantumbridgetech.com, 
    }
    \IEEEauthorblockA{
        \IEEEauthorrefmark{15}jeongwan.jin@nrc-cnrc.gc.ca,
        \IEEEauthorrefmark{16}hklo@ece.utoronto.ca,
        \IEEEauthorrefmark{17}l.qian@utoronto.ca,
        \IEEEauthorrefmark{18}jumpsya@gmail.com
    }
} 

\maketitle

{
    \begin{abstract}
\label{sec:abstract}

Quantum key distribution is information-theoretically secure, but its rates fall sharply with distance; symmetric pre-shared key schemes have no distance limit but are hard to distribute at scale. We combine them, using the distributed symmetric key establishment protocol. In the protocol, local distributors shorten every secure delivery of pre-shared random data to a metropolitan link, which quantum key distribution then secures with a one-time pad. We implement this between two cities with two quantum key distribution systems: a twin-field system over 100 km and a commercial coherent-one-way system over 200 m. The twin-field link yields asymptotic  (or finite-size) key rate of 31 bits (or 5.6 bits) per second, which translates to one 256-bit end-to-end key every 29 (or 161) seconds. We use this material to key a ten-minute video call between sites 350 km apart, re-keyed every 30 seconds. We therefore demonstrate that metropolitan-scale quantum key distribution rates are already sufficient to make symmetric key distribution scalable. 

\end{abstract}

\section{Introduction}

There is much interest in asymmetric or public-key cryptography. However, asymmetric cryptography, including post-quantum cryptography (PQC), rests on unproven assumptions about computational difficulty. No public-key scheme, including the post-quantum candidates currently under standardization, is provably secure against a computationally unbounded adversary \cite{dnd2023quantum2030}, and several candidates have already fallen to attacks on classical hardware \cite{sike_breaker, breaking_rainbow}. Worse than that, an adversary need not break a scheme today: encrypted traffic can be harvested now and decrypted later, once quantum computers running Shor's algorithm \cite{Shor_1997} become available, so data with a long confidentiality lifetime is already at risk. This has motivated a shift toward information-theoretically secure alternatives, namely Quantum Key Distribution (QKD) and pre-shared key (PSK) encryption, which have already been adopted in sectors handling sensitive long-lived data, such as banking and government \cite{ansi2023, csfc2022, Alia2024, HSBC}.

QKD allows remote users to establish shared encryption keys by encoding secret bits onto the properties of quantum states. Since these carriers cannot be copied or eavesdropped without notice to the communicating parties, this procedure achieves information-theoretic security (ITS). However, pre-shared keys for authentication are required to initialize a QKD session. Furthermore, its efficiency is limited by channel loss~\cite{Pirandola2017,Takeoka2014}. A variant of QKD, called twin-field QKD (TFQKD), can beat the direct-transmission secret key capacity bound~\cite{Lucamarini2018}, thus offering a promising approach to metropolitan-scale quantum networks that consist of long fibres as well as several lossy nodes.  

The difficulty with PSKs has never been their security, but their distribution. Pairwise sharing scales quadratically with the number of clients, requires a secure channel for every delivery and every subsequent rotation, meaning the replacement of a key once it has reached the end of its authorized usage period~\cite{nist-sp800-57}, and burdens existing clients whenever a new one joins. Key distribution centres (KDCs) remove the quadratic cost, but reintroduce a single point of failure whose compromise or unavailability breaks the whole network \cite{Blundo_dkdc_2005}. Fortunately, Distributed Symmetric Key Establishment (DSKE) \cite{Johannsson2024, Lo2022} addresses both failures at once: it distributes trust across a set of individually untrusted intermediaries, called Security Hubs, so that no single compromise or outage breaks the network, and it makes the cost of onboarding a client independent of the number of clients. The protocol carries a composable proof of end-to-end information-theoretic security \cite{lin2023composable}. Even with trust distributed across hubs, the one-time pre-shared random data (PSRD) delivery may still span intercontinental distances, which is cumbersome to realize. Local Distributors~\cite{vonwillich2024system} address this: a hub deploys distributors in regions of high client density, for example in Toronto and Ottawa, and each distributor delivers PSRD to nearby clients on the hub's behalf. Every client-facing delivery is then of short distance, making it far easier to perform physically, or to replace with a QKD link entirely. We describe DSKE and the concept of Local Distributors in detail in \Cref{sec:methods:dske}.

Several prior works have reported experimental combinations of DSKE and QKD~\cite{Johannsson2024, tessinari2026}. Lin et al.~\cite{Johannsson2024} first demonstrated replacing a distributor-client PSRD delivery with a QKD link, but used a single commercial QKD system, and demonstrated no long-distance (i.e., intercity) communication. More recently, Tessinari et al.~\cite{tessinari2026} demonstrated key forwarding, in which DSKE relays QKD keys between distant DSKE sites; however, QKD was not used to secure client PSRD deliveries, and the QKD systems came from a single vendor. In this paper, we demonstrate a network that provides quantum-safe communication over hundreds of kilometres with DSKE and QKD integrated, at key rates that sustain practical long-term operation. This combination of properties is difficult to obtain from any one primitive on its own: pairwise PSK networks are information-theoretically secure over unlimited distance but carry setup and rotation costs that prevent them from scaling, PQC scales over unlimited distance but rests on unproven computational assumptions, and QKD is information-theoretically secure with indefinite key replenishment but with key rates that fall rapidly with distance. 

In our network, Security Hubs implement Local Distributors, shortening every client-facing PSRD delivery to a regional link that QKD can secure, in the spirit of~\cite{vonwillich2024system}. This then separates a Security Hub into a central Security Server and several Local Distributors. We use two QKD systems of different type and vendor, a commercial Clavis III coherent-one-way QKD (COW-QKD) system and a homemade twin-field QKD (TFQKD) system, in separate distributor-client links, showing that DSKE is agnostic to the underlying QKD hardware. The resulting quantum-safe link carries a video chat of about 10 minutes between the NRC lab in Ottawa and the University of Toronto/Quantum Bridge in Toronto, and sustains an end-to-end key-material rate of one 256-bit key every 29 seconds (or every 161 seconds with finite-size key rates), a comfortable rotation interval for deployed encryptors. Notably, QKD fits well in between the client and distributor: while a server-distributor bulk shipment can be sized to last the network's lifetime, an equivalent lifetime shipment to every client is unattractive, since clients would need to receive, store, and protect large amounts of random data up front, which is unsuitable for storage-constrained clients such as embedded devices, an otherwise natural PSK use case~\cite{chan2003sensors}. QKD-secured deliveries instead refill clients on demand with low local storage requirements, while the server-distributor shipments, which we size for a realistic network in \Cref{sec:discussion}, need only be provisioned once, alongside the QKD infrastructure a metropolitan quantum network would deploy anyway.

    \section{Results}
\label{sec:results}

\subsection{Network Architecture}
\label{sec:results:network_architecture}

The network spans two cities, Toronto and Ottawa, and is shown in \Cref{fig:dske_qkd_architecture} (\Cref{fig:dske_qkd_topology} shows the topology, and \Cref{fig:dske_qkd_map} shows the physical layout). There are two Security Hubs and two clients, DSKE Alice in Toronto and DSKE Bob in Ottawa (the end-users of the system). Security Server 1 sits in Toronto and Security Server 2 in Ottawa (the servers are the central entity of the hub). Rather than delivering PSRD to distant clients directly, each hub operates one Local Distributor (LD) (\Cref{sec:methods:dske:local-distributor}) in each city: LD 1a and LD 1b belong to Security Hub 1, and LD 2a and LD 2b belong to Security Hub 2. Each client obtains a given hub's PSRD from that hub's corresponding distributor located in the client's own city, so every client-facing delivery is local. The hubs keep their distributors supplied by bulk physical shipments between cities, which was performed once alongside the network setup. Note that because the secure channel between the Security Servers and the clients is fulfilled by PSRD sharing, and the secure channels with the distributors are fulfilled by a physical delivery, the central servers need not be located in the vicinity of the rest of the network (i.e., Toronto or Ottawa). However, distributors and clients must be in proximity.

\begin{figure*}[ht]
    \centering
    \begin{subfigure}[b]{0.48\textwidth}
        \resizebox{\linewidth}{!}{
            \begin{tikzpicture}[
  >={Latex[length=2.0mm]},
  hub/.style={draw=black, line width=1pt, fill=orange!70!black!30,
              minimum width=22mm, minimum height=9mm, align=center, font=\small},
  ld/.style={draw=black, line width=1pt, fill=blue!60!white,
             minimum width=15mm, minimum height=7mm, align=center, font=\footnotesize},
  client/.style={draw=black, line width=1pt, fill=green!45!white,
                 minimum width=19mm, minimum height=9mm, align=center, font=\small},
  phys/.style={->, gray!60, dashed, line width=0.9pt},
  tfqkd/.style={->, red!75!black, line width=0.9pt},
  cow/.style={->, orange!80!black, line width=0.9pt},
  pub/.style={<->, black, densely dotted, line width=0.7pt},
  city/.style={draw=black, line width=1.1pt, dashed, inner sep=9pt},
  lbl/.style={font=\scriptsize, text=black},
  clab/.style={font=\small\itshape, text=black},
]
\node[hub]    (sh1)  at (1.9,5)   {Security Server 1};
\node[ld]     (ld1a) at (0.5,2.6) {LD 1a};
\node[ld]     (ld2a) at (4.4,2.6) {LD 2a};
\node[client] (alice) at (2.4,0.1) {DSKE Alice};
\node[hub]    (sh2)  at (12.6,5)   {Security Server 2};
\node[ld]     (ld2b) at (14.0,2.6) {LD 2b};
\node[ld]     (ld1b) at (10.1,2.6) {LD 1b};
\node[client] (bob)  at (12.1,0.1) {DSKE Bob};

\begin{scope}[on background layer]
  \node[city, fit=(sh1)(ld1a)(ld2a)(alice)] (tor) {};
  \node[city, fit=(sh2)(ld2b)(ld1b)(bob)]   (ott) {};
\end{scope}
\node[clab] at (tor.north) [yshift=3mm] {Toronto (UofT + QBT)};
\node[clab] at (ott.north) [yshift=3mm] {Ottawa (NRC)};

\draw[phys] (sh1) -- (ld1a);
\draw[phys] (sh2) -- (ld2b);
\draw[phys] (sh1) -- (ld1b);
\draw[phys] (sh2) -- (ld2a);

\draw[phys]  (ld1a) -- (alice);
\draw[tfqkd] (ld2a) -- (alice);
\draw[phys]  (ld1b) -- (bob);
\draw[cow]   (ld2b) -- (bob);
\node[lbl, text=red!75!black]    at (4.05,1.2) {TFQKD};
\node[lbl, text=orange!80!black] at (14.05,1.2) {Clavis III};

\draw[pub] (alice) -- (bob);
\node[lbl] at (7.25,-0.15) {public channel (DSKE key establishment)};

\begin{scope}[shift={(0,-2.15)}]
  \draw[phys]  (0,0)   -- (0.8,0);  \node[lbl,right] at (0.9,0)  {Physical PSRD delivery};
  \draw[cow]   (4.6,0) -- (5.4,0);  \node[lbl,right] at (5.5,0)  {QKD: Clavis III (COW)};
  \draw[tfqkd] (8.9,0) -- (9.7,0);  \node[lbl,right] at (9.8,0)  {QKD: TFQKD};
  \draw[pub]   (12.3,0)-- (13.1,0); \node[lbl,right] at (13.2,0) {Public channel};
\end{scope}
\end{tikzpicture}
        }
        \caption{System topology: the bounding boxes denote which city each device operates in. Each Security Hub "owns" a Local Distributor in each city, who is responsible for making the PSRD client deliveries in that city.}
        \label{fig:dske_qkd_topology}
    \end{subfigure}
    \hfill
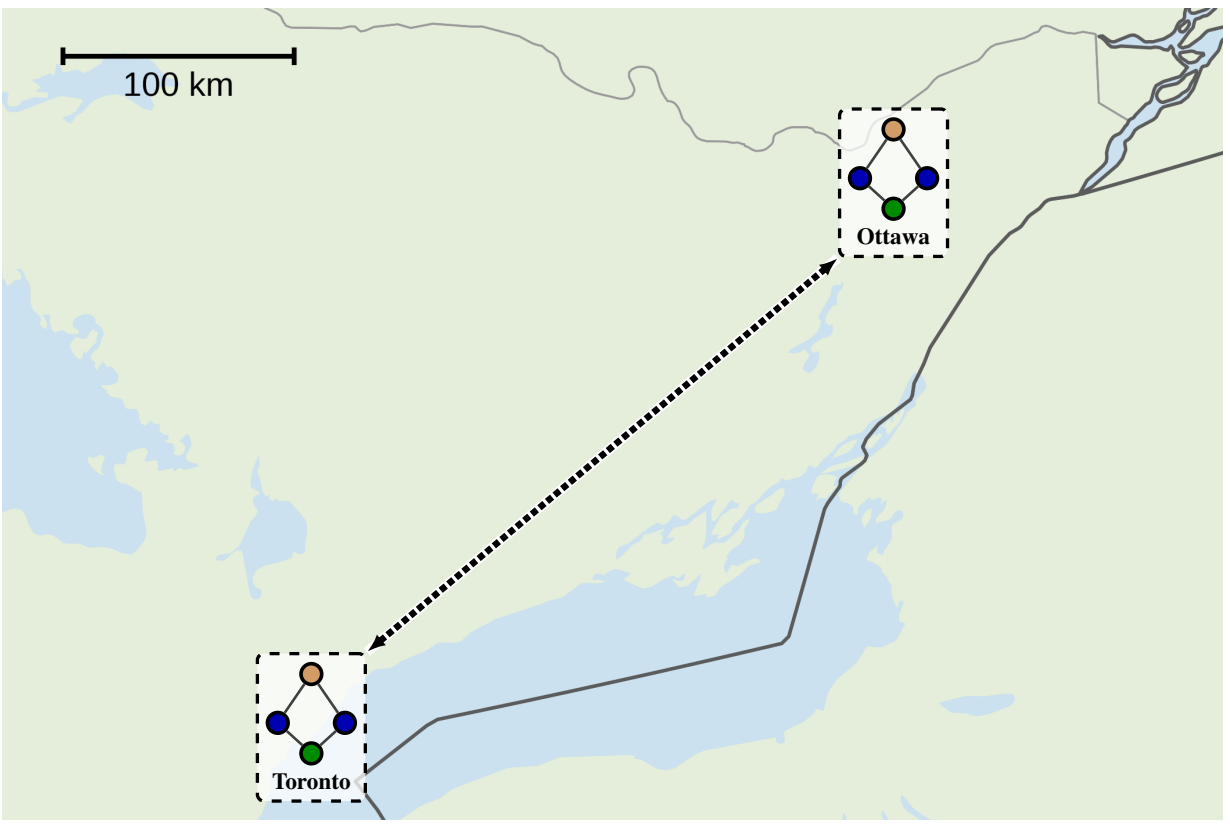
    \begin{subfigure}[b]{0.48\textwidth}
        \resizebox{\linewidth}{!}{
            \input{tikz/network_toronto_ottawa}
        }
        \caption{System map: using the same nodes as in \Cref{fig:dske_qkd_topology}, we place them on a map of southern Ontario, in each respective city. The separation between Toronto and Ottawa is about 350 km, or 450 km by road.}
        \label{fig:dske_qkd_map}
    \end{subfigure}
    \caption{DSKE+QKD network. Two Security Hubs each operating a Local Distributor (LD) in each city; each client receives PSRD from each hub, using each hub's corresponding Local Distributor located in the client's own city, thus allowing all PSRD client deliveries to be short. All PSRD deliveries from Security Servers to Local Distributors are physical, by design. Two client deliveries, corresponding to Local Distributors LD2a and LD2b, are secured by QKD - one by Clavis III (COW-QKD) in Ottawa, one by TFQKD in Toronto. The other two client deliveries, corresponding to Local Distributors LD1a and LD1b, are physical. Once DSKE keys are established, the two clients can communicate over a public channel, encrypted by DSKE keys.}
    \label{fig:dske_qkd_architecture}
\end{figure*}

Because the client-facing links are short, they can be served by QKD in place of physical delivery: PSRD is sent over ordinary fibre, OTP encrypted with keys generated by a QKD link, which preserves the information-theoretic security of the delivery. The network demonstrates this with two different QKD systems. For Security Hub 2, both of its Local Distributors perform client deliveries that are QKD-secured: LD 2a delivers its PSRD over a TFQKD link in Toronto (\Cref{sec:methods:tfqkd}), and LD 2b delivers its PSRD over a Clavis III COW-QKD link in Ottawa (\Cref{sec:methods:clavis}). We chose two heterogeneous QKD links to show that the integration of QKD-secured hubs into the overall network is protocol agnostic. For Security Hub 1, both of its Local Distributors perform physical client deliveries (the conventional delivery method). This hybrid configuration was chosen intentionally to demonstrate that DSKE seamlessly combines physical and QKD-secured hubs in the same network. Once setup is complete, the clients and servers exchange DSKE messages over public channels. These messages contain shares of the underlying secret being relayed to the other client, where a threshold number of shares must be acquired to reconstruct the secret. PSRD is used to create the underlying secret, to one-time pad (OTP) encrypt all server and client messages, and for both the message and secret authenticating tags (DSKE is covered in more detail in \Cref{sec:methods:dske}). In our network, since we have 2 hubs, we set the threshold number of shares to 2, so a client must receive shares from both hubs. Note that this means we do not demonstrate fault tolerance in our setup (it was demonstrated in \cite{Johannsson2024, Lo2022}), as both shares must be available to reconstruct the key.

\subsection{Twin-field quantum key distribution performance}
\label{sec:results:tfqkd}

\Cref{tab:tfqkd_2user} reports the measured operating point of the TFQKD link, over a 100\,km channel with 42\,dB overall loss; the apparatus and its settings are referenced in \Cref{sec:methods:tfqkd}. We achieve a quantum bit error rate (QBER) of 2.92\%, the average of $D_0$ and $D_1$. The secure key rates in the infinite-data and finite-data cases are $6.249\times10^{-5}$ and $1.111\times10^{-5}$ bits per pulse, respectively, the latter at a block of $10^{10}$ pulses. Pulses are generated at a repetition rate of 10\,MHz with a burst duty cycle of 5\%, so the infinite-data rate corresponds to approximately 31 bits per second of distilled key.

\begin{table*}[htbp]
    \centering
    \caption{Parameters and key rates (bits per pulse) in two-user Sagnac TFQKD. The detector efficiency (10\%) is attributed as part of the channel loss. Here $s_A,s_B$ are signal intensities (average photon number per pulse) for TF-Alice and TF-Bob, respectively; $\mu,\nu$ are decoy intensities; $P_s,P_\mu,P_\nu$ are probabilities of sending intensities; QBER is quantum bit error rate. The data size for the finite-data case is $10^{10}$.}
    \label{tab:tfqkd_2user}
    \resizebox{\textwidth}{!}{
    \begin{tabular}
    {cccccccccccccc}
    \toprule
    \multicolumn{2}{c}{\textbf{Channel}}&\multicolumn{7}{c}{\textbf{Intensity}}&\multicolumn{2}{c}{\textbf{QBER}}&\multicolumn{2}{c}{\textbf{Key rate} ($\times10^{-5}$ bits per pulse)}\\
    \cmidrule(lr){1-2}\cmidrule(lr){3-9}\cmidrule(lr){10-11}\cmidrule(lr){12-14}
    Loss (dB) & Distance (km) & $s_A$ & $s_B$ & $\mu$ & $\nu$ & $P_s$ & $P_\mu$ & $P_\nu$ & $D_0$ & $D_1$ & Infinite data & Finite data & \\
    \midrule
    42 & 100 & 0.014(2) & 0.014(2) & 0.5120 & 0.1469 & 0.8248 & 0.0174 & 0.0496 & 2.88\% & 2.95\% & 6.249 & 1.111 \\
    \bottomrule
    \end{tabular}
    }
\end{table*}

\subsection{Quantum key distribution post-processing performance}
\label{sec:results:postprocessing}

Raw key material from the TFQKD experiment is distilled by the software pipeline described in \Cref{sec:methods:post-processing}. Because error correction and privacy amplification are interchangeable modules, we first evaluated both reconciliation implementations on common input. \Cref{fig:ec-efficiency} is measured on synthetic strings with injected errors, and reports the efficiency $f$ of Cascade and of LDPC at code rates $1/2$ and $1/3$ as a function of bit error rate, where $f$ is the number of bits revealed during reconciliation divided by the Shannon minimum of \Cref{eq:leak-ec}. For most of the examined range (including our operating point), Cascade achieves lower $f$, and therefore reveals fewer bits, than either fixed-rate LDPC code, so we accordingly used Cascade for the distillation reported below.

\begin{figure}[t]
    \centering
    \resizebox{\columnwidth}{!}{
        \begin{tikzpicture}
\begin{axis}[
    conferenceplot,
    xlabel={Bit Error Rate},
    ylabel={Error Efficiency $f$},
    ymin=1, ymax=2,
    xtick={0,0.05,...,0.25},
    scaled x ticks=false,
    xticklabel style={/pgf/number format/.cd, fixed, fixed zerofill, precision=2},
    legend pos=north east,
]
    \addplot table[x=x, y=y]  {plots/efficiency/cascade.dat}; \addlegendentry{$\texttt{cascade}$}
    \addplot table[x=x, y=y]  {plots/efficiency/ldpc50.dat}; \addlegendentry{$\texttt{ldpc with rate of 1/2}$}
    \addplot table[x=x, y=y]  {plots/efficiency/ldpc33.dat}; \addlegendentry{$\texttt{ldpc with rate of 1/3}$}

    \draw[dashed, black!60, line width=0.6pt]
        ({rel axis cs:0,0}|-{axis cs:0,1}) -- ({rel axis cs:1,0}|-{axis cs:0,1});
    \addlegendimage{dashed, black!60, line width=1pt}
    \addlegendentry{minimum}
\end{axis}
\end{tikzpicture}
    }
    \caption{Error-correction efficiency for the Cascade and LDPC modules as a function of error rate, run on synthetic data with injected errors. The efficiency $f$ is the true number of bits revealed during reconciliation divided by the theoretical minimum (\Cref{eq:leak-ec}), with $f = 1$ the optimum.}
    \label{fig:ec-efficiency}
\end{figure}
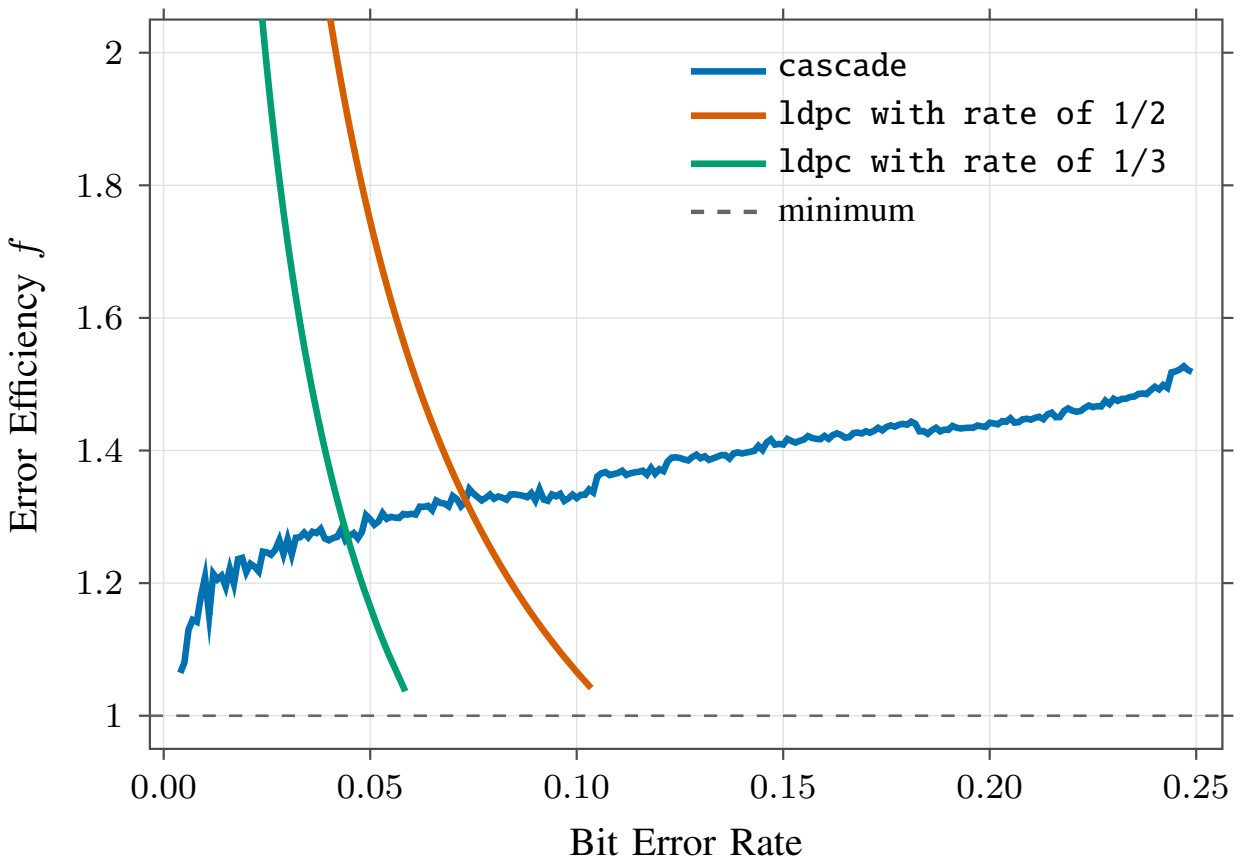

Starting from 1,067,406 sifted bits, the end-to-end accounting is given in \Cref{tab:postprocessing}. Error estimation reveals and discards 2\% of the bits and returns an estimated bit error rate of 0.0294, in close agreement with the measured QBER. We use a phase error rate of 0.20, which is model-derived. Reconciliation reveals 249,029 bits against a Shannon minimum of 200,187, an efficiency of $f = 1.244$. Privacy amplification consumes a further 755,174 bits, set by the phase error rate $p$. Transcript authentication costs 256 bits per round, and the number of bits equal to the reconciliation leakage and authentication cost is clipped from the distilled output to replenish the one-time pad pool. The process yields 41,472 usable bits, or 162 keys of 256 bits, for a final key yield of 0.0389 with respect to the sifted input.

\begin{table}[t]
    \centering
    \caption{End-to-end post-processing accounting for the two-user TFQKD data, for the Cascade error-correction module. Note that the phase error rate $p$ is model-derived.}
    \label{tab:postprocessing}
    \begin{tabular}{lcc}
        \toprule
        \textbf{Input} \\
        Input sifted bits $n$           & 1,067,406 \\
        Bit error rate $e$ (QBER)       & 0.0292 \\
        Phase error rate $p$            & 0.20 \\
        \midrule
        \textbf{Error Estimation} \\
        Fraction of bits revealed for error estimation & 0.02 \\
        \textit{\textbf{Estimated}} bit error rate $e$    & 0.0294 \\
        Bits after error estimation $n$ & 1,046,052 \\
        \midrule
        \textbf{Error Correction} \\
        Minimum Revealed bits $r_{EC}$             & 200,187 \\
        Revealed bits $f\times r_{EC}$               & 249,029 \\
        Efficiency $f$                & 1.244 \\
        \midrule
        \textbf{Privacy Amplification} \\
        Consumed bits due to privacy amplification $r_{PA}$ & 755,174 \\
        Bits after privacy amplification $n - r_{PA}$ & 290,878 \\
        \midrule
        \textbf{Authentication} \\
        Bits after key clipping (error correction) $\ell$ & 41,849 \\
        Bits consumed due to authentication (both directions) & 256 \\
        \midrule
        \textbf{Final Key} \\
        End bits $\ell$ & 41,593 \\
        $256$-bit keys produced & 162 \\
        Number of usable output bits (bytes) & 41,472 (5,184) \\
        Final key yield & 0.0389 \\
        \bottomrule
    \end{tabular}
\end{table}
\subsection{Clavis III link performance}
\label{sec:results:clavis}

The Clavis III COW-QKD system was operated over 200\,m of optical fibre at an attentuation of 0.25 dB/km. \Cref{tab:cow} reports the measured operating point: a QBER of 2.90\% and a distilled secret key rate of 3072 bits per second.

\begin{table}[t]
    \centering
    \caption{Parameters and key rates for the Clavis III COW-QKD run}
    \label{tab:cow}
    \begin{tabular}{lc}
        \toprule
        Quantity & Value \\
        \midrule
        Fibre attenuation       & 0.25 dB/km \\
        Distance            & 200 m \\
        Channel loss        & 0.05 dB \\
        QBER                     & 2.90 \% \\
        Secret key rate          & 3072 bps\\
        \bottomrule
    \end{tabular}
\end{table}

\subsection{Conversion of QKD key material into DSKE keys}
\label{sec:results:conversion}

Because PSRD is delivered under a one-time pad keyed by QKD output (\Cref{sec:methods:integration:psrd}), each PSRD byte carried on a QKD-secured link costs exactly one QKD key byte, and QKD key material therefore converts to DSKE keys at a fixed rate. A DSKE key of $m$ bytes depletes each participating client-hub table by $m + 80$ bytes (see \Cref{sec:methods:integration:accounting}). For a 256-bit key, $m = 32$, so each table gives up 112 bytes per key, of which $32/112 \approx 28.6\%$ is key material and the remainder is authentication overhead. This means that 896 bits of QKD/PSRD corresponds to 256 bits of DSKE key.

Applying this to the two measured links gives the DSKE key rates each can sustain. The Clavis III link, at 3072 bits per second and 896 bits of QKD key per 256-bit DSKE key, supports about 3.4 DSKE keys per second, or one key every 0.29 seconds, over a channel distance of 200 m. The TFQKD link, at 31 bits per second, supports one 256-bit DSKE key every 29 seconds, over a channel distance of 100 km. For the end-to-end key supply, we use the slower of the two links and therefore get one DSKE key every 29 seconds. In our demonstration, it is important to note that PSRD deliveries weren't being made asynchronously as QKD keys were generated. Instead, the QKD keys were generated, then the PSRD was shipped, one-time-pad encrypted with these QKD keys, from which the DSKE keys were generated at every key rotation as requested by the video call.
\subsection{End-to-end demonstration}
\label{sec:results:demo}

As mentioned in \Cref{sec:results:network_architecture}, the end-users of the system are DSKE Alice and DSKE Bob. To exercise the network end-to-end, the two DSKE Clients held an encrypted video call keyed entirely by DSKE material derived from the QKD-secured deliveries. DSKE Alice ran in Toronto and DSKE Bob in Ottawa, roughly 350\,km apart. The connection ran through a WireGuard tunnel whose pre-shared key was supplied by the DSKE Clients over the ETSI GS QKD 014 interface and rotated every 30 seconds; the implementation is described in \Cref{sec:methods:demo}.

Setting up the call was low-latency, as only a few background messages are required to flow through an intermediate server to set up the connection before it becomes peer-to-peer. The call ran for approximately 10 minutes, implying 20 rotations. Media continued uninterrupted across every key rotation, with both endpoints restarting WireGuard on the new pre-shared key and the peer retrieving the matching key by identifier. The key management and encryption layer is entirely hidden from the user, making the encrypted call easy to use.

    \section{Discussion}
\label{sec:discussion}





The demonstration of \Cref{sec:results:demo} demonstrates that the generated QKD keys are able to support the demand of a re-keyed video call; here, we extend that accounting to the long-run key rates of both QKD systems, the distances over which those rates hold, and the logistics of scaling the network beyond two clients.

In \Cref{sec:results:conversion}, we showed that if running online, meaning that PSRD shipments were made when enough QKD material was present, DSKE could theoretically operate at a key rate of 1 DSKE key every $29$ seconds. This closely exceeds the $30$-second rotation interval used in the demo (\Cref{sec:results:demo}). Thus, the demonstrated call could in principle be sustained indefinitely by the TFQKD link. Conventionally, there are two main reasons to rotate a key. Firstly, as a key is used many times, it slowly leaks information, thus requiring refreshing. Second, key rotation presents a moving target, as an adversary would have to continually break the encryption to have uninterrupted access to a stream of data. For the latter reason, key rotation can be done on the order of minutes, such as WireGuard's \cite{wireguard} standard 120-second session key rotation interval, hence why we chose a 30-second interval for the demo, despite it being conservatively short. In cloud applications, it is common to rotate keys on the order of days to years~\cite{google-kms-rotation}.

In addition, these rates hold at realistic metropolitan distances, allowing a Local Distributor to serve clients across an entire city rather than only across a laboratory. This experiment used a 200 m optical fibre (\Cref{sec:results:clavis}), but the Clavis III platform specifies a key rate of $1400$ bits per second at $12$\,dB of channel loss~\cite{clavis3manual}. With the used fibre attenuation of $0.25$\,dB/km at $1550$\,nm~\cite{guide_patch_cords}, this corresponds to a $48$\,km link sustaining about $1.6$ DSKE keys per second (extrapolated). The TFQKD link in this work already operates over a $100$\,km channel, itself a metropolitan-scale distance, at a rate matching the rotation interval used in the demo. Distributor-client links at metropolitan and even regional ($\sim$100 km) scale can therefore sustain re-keying far faster than deployed systems require.

Finally, we estimate the bulk shipments needed to keep the Local Distributors themselves supplied in a network of realistic, global size. Each $256$-bit DSKE key depletes $112$ bytes from each participating client-hub table (\Cref{sec:results:conversion}), so a distributor serving $c$ clients, each establishing keys at rate $r$, must deliver $112 \times r \times c$ bytes of PSRD per second, and its PSRD stock drains at the same rate. For a network of $1000$ clients, each rotating a key every $30$ seconds around the clock (conservatively high), a distributor consumes about $320$\,MB per day, so a single $1$\,TB shipment from its Security Server lasts over eight years. Even in an aggressive regime where every client rotates once per second, consumption is under $10$\,GB per day and a $1$\,TB shipment lasts about three months. Since commercial transfer devices carry data at the petabyte scale~\cite{aws_snowball}, conceivable server-distributor PSRD shipments remain infrequent, and practically, a once-performed step in the setup phase, as the data may outlive the network lifetime.

Several aspects of this demonstration fall short of a deployed system. Firstly, the twin-field experiment implements only the signal basis, and the decoy-state data is obtained from a channel model rather than from measurement. This means that the phase error rate that sets the privacy-amplification term, and hence the key rates we report, isn't based on observed statistics. Table \ref{tab:tfqkd_2user} quotes a finite-data rate at a block of $10^{10}$ pulses, requiring a longer run to approach the asymptotic key rate. The bitstring generated (1.07 Mbits) therefore wouldn't, by itself, have been generated on a long enough run to achieve that key rate. The Clavis III link was operated at bench distance over $200$\,m, and the metropolitan figure quoted above is extrapolated from the platform specification rather than measured. For DSKE, the demonstration runs two Security Hubs with the threshold set to $k = n = 2$, so every share is required, and no fault tolerance is exercised. Pre-shared random data was also delivered in a single batch before the call rather than being continually replenished online, so the claim that the QKD system could indefinitely sustain the video call follows from measured key rates alone. Demonstrating asynchronous replenishment on more hubs and a larger client population are the natural next steps.

The remaining gap to global scale is small. DSKE itself imposes no distance limit; the long-haul segments of the network carry only public key-establishment messages, and the secure deliveries are confined to metropolitan distributor-client links that QKD already serves at the required rates. Together with recent demonstrations of intercontinental DSKE key forwarding~\cite{tessinari2026}, extending the present architecture to additional hubs, distributors, and clients is merely a matter of deployment, positioning DSKE with QKD-secured delivery as a practical route to information-theoretically secure key distribution at a global scale.

    \section{Methods}
\label{sec:methods}

In this section, we describe the modules making up our network as described in \Cref{sec:results:network_architecture}. In each of the following subsections, we use the names Alice and Bob to denote entities in the respective sub-networks. To avoid confusion, we prefix the names concerning TFQKD (\Cref{sec:methods:tfqkd}) with 'TF-', and concerning the Clavis III system (\Cref{sec:methods:clavis}) with 'Clavis III-', and since the greater network's Alice and Bob match with DSKE's Alice and Bob, we don't prefix those names.


\subsection{Distributed Symmetric Key Establishment (DSKE)}
\label{sec:methods:dske}

Distributed Symmetric Key Establishment (DSKE) is a key-distribution protocol that allows any two parties in a network to agree on a symmetric key with information-theoretic security, without prior pairwise contact and without relying on any single trusted intermediary~\cite{Lo2022, lin2023composable}. It is motivated by the two ways in which conventional pre-shared key systems fail to scale. Pairwise pre-shared keys require a secure channel between every pair of users, so both the initial setup and the subsequent key rotation cost $O(N^2)$ in the number of users $N$, and each new user must exchange keys with every existing user before it can communicate. A centralized KDC reduces this cost to $O(N)$, but holds enough information to reconstruct every key in the network, so its compromise breaks confidentiality everywhere and its unavailability, for example under a denial-of-service attack, halts key distribution entirely~\cite{Blundo_dkdc_2005}. DSKE avoids both problems by distributing trust across $n$ individually untrusted intermediaries, called Security Hubs, using an $(n,k)$-threshold secret-sharing scheme. Confidentiality is preserved unless $k$ or more hubs are compromised, and key agreement still succeeds when a bounded number of hubs are unavailable or actively malicious, so there is no single point of failure. Onboarding a client costs one secure delivery of pre-shared random data (PSRD) per hub, so setup scales with the number of hubs rather than with the number of clients, requires no broadcast channel, and leaves existing clients unaffected. After this one-time setup, all communication runs over insecure public channels, with authentication, confidentiality, and secret validation all derived from the same shared random data. 

In this section we first describe the abstract components of the protocol (\Cref{sec:methods:dske:primitives}), then the protocol itself together with the argument for its security (\Cref{sec:methods:dske:protocol}), and finally the Local Distributor, an architectural element that makes the one-time setup practical at a global scale (\Cref{sec:methods:dske:local-distributor}).

\subsubsection{DSKE Primitives}
\label{sec:methods:dske:primitives}

The protocol is built from a small number of components.

\begin{enumerate}
    \item \textbf{DSKE Client}: A client is an end user, such as Alice or Bob, that uses DSKE to establish symmetric keys with other clients. These keys can then be consumed by other systems, for example to seed symmetric ciphers or authentication schemes. A client holds confidential random data shared with each intermediary and requires no dedicated cryptographic hardware.
    \item \textbf{Security Hub}: A Security Hub is one of $n$ intermediaries, labelled $P_1, \dots, P_n$, that re-encrypt and relay client key material; a hub never generates a client's key itself. Hubs are individually untrusted, and the protocol remains secure as long as the number of compromised hubs stays below a threshold (defined in \Cref{sec:methods:dske:protocol}).
    \item \textbf{Pre-Shared Random Data (PSRD)}: During a one-time setup, each hub-client pair establishes a shared table of random data, the pre-shared random data. Each hub knows only its own tables and has no information about the data held by any other hub. The data is delivered securely, and every element is used exactly once before being erased. This single-use discipline is what gives the protocol one-time pad confidentiality and information-theoretic secure authentication.
    \item \textbf{Secret Sharing}: DSKE uses an $(n,k)$ threshold secret-sharing scheme, concretely Shamir's scheme~\cite{shamir1979share}. A secret is split into $n$ shares such that any $k$ shares reconstruct it, while any $k-1$ shares reveal no information about it, in the information-theoretic sense. The parameters $(n,k)$ are the central security knobs: $k$ controls confidentiality (the leakage threshold) and $n-k$ controls robustness against disruption.
    \item \textbf{Message and Secret-Authenticating Tags}: Two authentication mechanisms are used, both built from Wegman-Carter hash functions keyed by PSRD~\cite{wegman1981new}. A message tag authenticates each hub-client message. A secret-authenticating tag $o^{A} := h'_{u^{A}}(S^{A})$ lets the receiver validate the reconstructed key without any key pre-shared between sender and receiver. Here $h'$ denotes a family of Wegman-Carter hash functions, and the subscript indicates the member of that family selected by the key $u^{A}$, so the tag is the hash of the secret $S^{A}$ under the key $u^{A}$. Both $u^{A}$ and $S^{A}$ come from the same reconstructed value $u^{A}\,\|\,S^{A}$, meaning the validation key is delivered by the sharing scheme itself. This construction is a key novelty of DSKE and does not weaken the confidentiality of the sharing scheme~\cite{lin2023composable}.
\end{enumerate}

\subsubsection{Basic Protocol}
\label{sec:methods:dske:protocol}

We describe the protocol for one-way key agreement from a sender (Alice) to a receiver (Bob); two-way communication is obtained by running two independent instances. The protocol proceeds in four phases, summarized in \Cref{fig:dske-overview}.

\begin{figure}[t]
    \centering
    \resizebox{\columnwidth}{!}{
        \begin{tikzpicture}[
  >={Latex[length=2.5mm]},
  client/.style={draw=black, line width=1pt, fill=green!35!white,
                 minimum width=24mm, minimum height=15mm, align=center},
  hub/.style={draw=black, line width=1pt, fill=violet!45!white,
              minimum width=15mm, minimum height=8mm, align=center},
  shareA/.style={->, black, line width=0.9pt},
  shareB/.style={->, black, line width=0.9pt},
  ann/.style={align=center, font=\footnotesize, text=black},
]
\node[client] (alice) at (0,0) {\textbf{Alice}\\[1pt]\footnotesize sender client};
\node[client] (bob)   at (9,0) {\textbf{Bob}\\[1pt]\footnotesize receiver client};

\node[hub] (p1) at (4.5, 1.9) {$P_1$};
\node[hub] (p2) at (4.5, 0.6) {$P_2$};
\node      (pd) at (4.5,-0.45) {$\vdots$};
\node[hub] (pn) at (4.5,-1.7) {$P_n$};

\begin{scope}[on background layer]
  \node[draw=black, dashed, line width=0.8pt, inner sep=7pt, fill=none,
        fit=(p1)(pn)] (hubbox) {};
\end{scope}
\node[ann, above=2mm of p1] {Security Hubs\\[-1pt]\itshape individually untrusted};

\draw[shareA] (alice.east) -- (p1.west);
\draw[shareA] (alice.east) -- (p2.west);
\draw[shareA] (alice.east) -- (pn.west);

\draw[shareB] (p1.east) -- (bob.west);
\draw[shareB] (p2.east) -- (bob.west);
\draw[shareB] (pn.east) -- (bob.west);

\node[font=\footnotesize] at (2.25,1.15) {$Z_i^{A}$};
\node[font=\footnotesize] at (6.75,1.15) {$Z_i^{B}$};

\node[ann, below=2mm of alice] {\footnotesize share generation;\\[-1pt]
      tag $o^{A}=h'_{u^{A}}(S^{A})$};
\node[ann, below=2mm of bob]   {\footnotesize reconstruct from $k$ shares;\\[-1pt]
      validate against $o^{A}$};

\end{tikzpicture}
    }
    \caption{Overview of the DSKE protocol. After a one-time setup distributes pre-shared random data (PSRD) between each client and each hub (not shown here), Alice generates $n$ shares of a secret, encrypts each under the PSRD it shares with the corresponding hub, and sends them via the hubs. Each hub re-encrypts its share under its PSRD with Bob and forwards it; Bob reconstructs and validates the key.}
    \label{fig:dske-overview}
\end{figure}
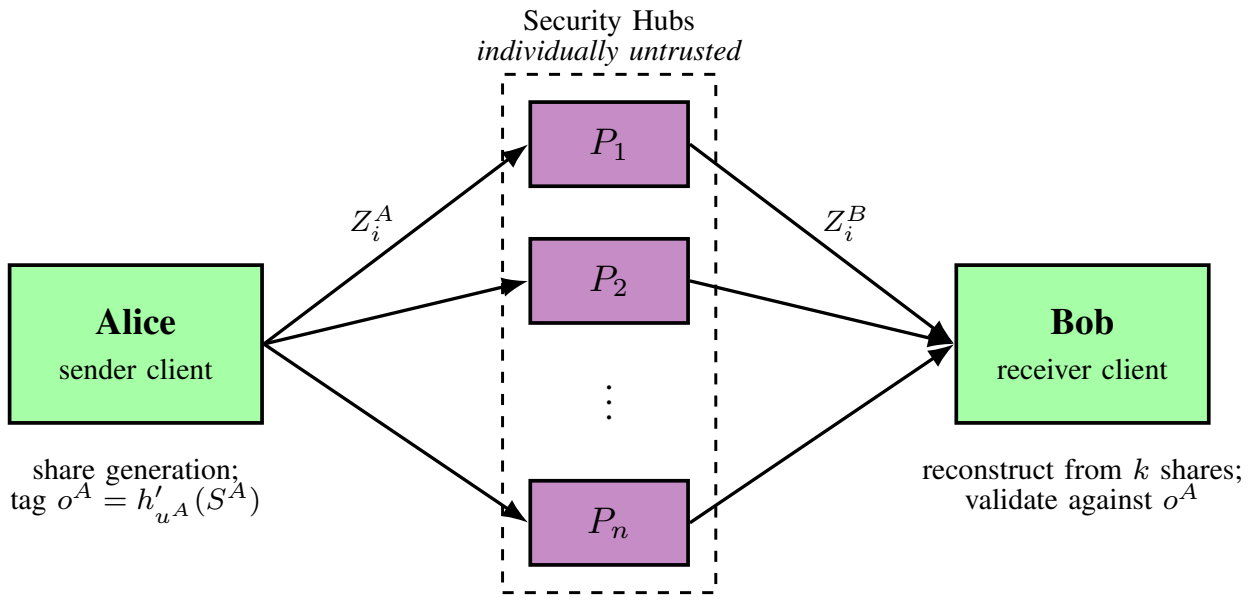

\begin{enumerate}
    \item \textbf{PSRD generation and distribution}: When a client joins the network, each hub generates a block of random data, keeps a private copy, and securely delivers a copy to the client, so that each client shares a PSRD table with every hub. This is the only phase that requires a secure channel; in a typical DSKE network this means a physical delivery, which preserves information-theoretic security. All later communication may take place over public channels.
    \item \textbf{Peer identity establishment}: Alice and Bob establish each other's identities. The PSRD shared during setup already authenticates each client to each hub, so a client can validate a peer by querying the hubs and accepting only a consensus identity. This relies on information-theoretically secure message tags, as does all subsequent communication with the hubs.
    \item \textbf{Key agreement}: Alice draws unused PSRD and generates $n$ shares of the secret $S^{A}$ together with the tag $o^{A}$. She one-time pad encrypts each share under the PSRD she shares with the corresponding hub and sends it, with a message tag, to that hub. An honest hub validates the message, decrypts the share, re-encrypts it under the PSRD it shares with Bob, and forwards it with $o^{A}$. Once Bob holds at least $k$ valid shares, he reconstructs candidate secrets from subsets of $k$ shares.
    \item \textbf{Secret validation}: Bob discards every candidate that fails the relation $o^{A} = h'_{u^{A}}(S^{A})$. If exactly one candidate remains, he accepts it as the shared key; if none remain, or several distinct candidates survive, he aborts. Only Bob learns whether the protocol completed.
\end{enumerate}

The security of DSKE rests on the secret-sharing primitive and the single-use PSRD discipline, and is proven against a computationally unbounded adversary in~\cite{lin2023composable}. Confidentiality of the sender's key is breached only if at least $k$ of the hubs that Alice uses are compromised, so $k$ is the leakage threshold. Correctness and authenticity come from the secret-authenticating tag, which lets Bob detect a tampered reconstruction without a key pre-shared with Alice; its forgery probability is bounded by the collision probability of the hash family. The protocol is also robust against denial of service when the number of compromised or failed hubs does not exceed $\min(n-k,\,k-1)$. Because these guarantees depend only on the threshold $k$ and not on any computational assumption, they hold even against an adversary equipped with a quantum computer~\cite{Lo2022}~\cite{Johannsson2024}. The proof relies on the following assumptions~\cite{lin2023composable}:

\begin{itemize}
    \item the one-time PSRD delivery uses secure channels that guarantee confidentiality, integrity, and authenticated identity;
    \item the two end users, Alice and Bob, are honest;
    \item the number of compromised hubs is below a known threshold; compromised hubs may deviate arbitrarily but cannot access or modify data held by honest parties, so the hubs are trustworthy as a collective and secure from the end users;
    \item for the robustness guarantee, the number of hubs that are compromised or fail is bounded by a known value, and the adversary is passive on the communication links (eavesdropping but not tampering).
\end{itemize}

Together these properties make DSKE scalable: onboarding a client costs work proportional to the number of hubs $n$ rather than to the number of clients $N$; adding a new client requires no new key material at existing clients; there is no fundamental distance limit; and the protocol is entirely software-based~\cite{Johannsson2024}.

\subsubsection{Local Distributor}
\label{sec:methods:dske:local-distributor}

The setup phase makes one demanding requirement: the PSRD must reach each client over a secure channel (\Cref{sec:methods:dske:protocol}, phase~1). With a single server per hub, this means physically shipping a storage device to every client it serves, possibly across thousands of kilometres, and repeating the shipment whenever a client's table is depleted. This logistics cost, rather than any limitation of the core protocol, is the practical bottleneck to running DSKE at a global scale.

A Local Distributor~\cite{vonwillich2024system} addresses this. This splits the concept of a Security Hub into a central server called the Security Server, and a fleet of Local Distributors deployed in regions of high client density. A Local Distributor generates PSRD locally, ships bulk blocks to its Security Server, and makes shorter deliveries to nearby clients, recording with the server which block was delivered to which client. Once a block is delivered and recorded, the distributor erases its copy, so it retains no lasting secret material and wouldn't need to remain online. Note that because the Security Server and Local Distributor securely share this PSRD, the security analysis of \Cref{sec:methods:dske:protocol} is unchanged, so long as we treat a hub as compromised if either the server or any of its distributors are individually compromised. Since a Local Distributor erases PSRD immediately after delivery and only handles regional clients, a compromised distributor only affects the clients it serves (or the specific un-erased batch), limiting its effect on the entire hub.



With this, the client-facing delivery shrinks from a potentially intercontinental server-client link to a regional distributor-client one. Short links make secure physical delivery far easier, since a client may need to travel only a short distance to collect its PSRD. At these distances, the delivery wouldn't even need to be physical. QKD provides information-theoretically secure key exchange over short and medium fibre, so a QKD link between a distributor and a client can replace the shipment: PSRD is sent over a public fibre under a one-time pad keyed by QKD, enabling on-demand, autonomous refills rather than scheduled courier deliveries~\cite{Johannsson2024}.

Demonstrated QKD performance already covers this regime. Twin-field QKD has been run over $1002$\,km of fibre in the laboratory~\cite{PhysRevLett.130.210801}, placing the sub-$1000$\,km range of a Local Distributor well within QKD's reach, and coherence-based twin-field QKD has been operated over a deployed $254$\,km commercial link at $110$ bits per second~\cite{Pittaluga2025}, confirming feasibility on installed fibre.

\subsection{Twin-field quantum key distribution}
\label{sec:methods:tfqkd}

\subsubsection{Protocol}
\label{sec:methods:tfqkd:protocol}

The TFQKD system adopts the protocol and finite-size security analysis in Refs.~\cite{Curty2019, Wang2020} to optimize the key rate. The key steps are summarized as follows. Two users (TF-Alice and TF-Bob) choose between $X$ and $Z$ basis and prepare weak coherent pulses (WCPs). For the $X$ basis (signal states), the users randomly add a $0$ or $\pi$ phase and set the intensity of states to $s$. For the $Z$ basis (decoy states), the users add a random phase and choose the intensity from a set of decoy settings $\{\mu,\nu,\omega\}$, where $\omega$ is the vacuum state, according to probabilities $P_\mu, P_\nu, P_\omega$. TF-Alice and TF-Bob send their prepared WCPs to an untrusted central relay, TF-Charlie. At TF-Charlie’s station, the incoming WCPs interfere with each other at a beam splitter followed by two single-photon detectors, $D_0$ and $D_1$. TF-Charlie announces the measurement results and the two users declare which basis they selected. Based on the information announced, the two users distill the secret key. The instances where both users chose the $X$ basis are used to form the raw key and determine the QBER. In this work, we implement only the signal basis in experiment and use a simulated channel model to estimate the decoy basis data.

\subsubsection{Experiment}
\label{sec:methods:tfqkd:experiment}

The TFQKD protocol is implemented using the fibre-based Sagnac interferometer of Refs.~\cite{Zhong2019,Zhong2021, Zhong2022PRApp,Mandil2025}, to which we refer for the full experimental description. Each user's station contains an intensity modulator (IM) and a phase modulator (PM) for encoding. TF-Charlie is separated from each user by 50\,km, so the channel distance between TF-Alice and TF-Bob is 100\,km. The signal and modelled decoy settings are given in \Cref{tab:tfqkd_2user}.

\subsection{Post-Processing}
\label{sec:methods:post-processing}

The raw key (output of the experiment) is a pair of correlated but non-identical bit strings, one per user, differing wherever the channel introduced an error. A software pipeline running between two peers turns these into a shared, secret, error-free key through error estimation, error correction, correction verification, privacy amplification, and storage. Every bit revealed over the public channel (due to error correction) is one-time pad encrypted with previously established secret bits, which is required for information-theoretic security, as in \cite{Lo_2003}. The final key length due to post-processing is given by the asymptotic key rate equation, where we note that the experimental key rate would approach this for a long-running experiment:

\begin{subequations}
    \label{eq:final-key-length}
    \begin{align}
        \ell &= n - f\,r_{\mathrm{EC}} - r_{\mathrm{PA}} - r_{\mathrm{auth}}, \label{eq:final-key-length-total} \\
        r_{\mathrm{EC}} &= n\,H(e), \label{eq:leak-ec} \\
        r_{\mathrm{PA}} &= n\,H(p), \label{eq:leak-pa} \\
        r_{\mathrm{auth}} &= 256 \text{ bits} \label{eq:leak-auth}
    \end{align}
\end{subequations}

\noindent where $n$ is the reconciled key length and the three subtracted terms are the theoretical bits consumed by error correction, $f\times r_{\mathrm{EC}}$, by privacy amplification, $r_{\mathrm{PA}}$, and by Wegman-Carter authentication~\cite{wegman1981new}, $r_{\mathrm{auth}}$, respectively. $e$ is the bit error rate, $p$ is the phase error rate, $H$ is the binary Shannon entropy, and $f$ is the error-correction efficiency (correction for real implementations of error-correction). Note that the true final key yield incorporates bit losses from both \Cref{eq:final-key-length} and properties of the post-processing, such as truncation of the final key, bits revealed during parameter estimation, and statistical variance in efficiency of the error correction protocol.

This post-processing module is run only on the twin-field data (\Cref{sec:results:tfqkd}), and not the Clavis III data, as the system has post-processing built into it. The twin-field data is already sifted before reaching this stage, so we skip sifting and begin with error estimation. The peers reveal and discard a fixed fraction of the bits, count the disagreements, and take the result as the bit error rate $e$ that parameterizes error correction; the phase error rate $p$ is model-derived. Error correction reconciles the two strings; correction verification compares SHA3-512 hashes of the corrected keys to confirm that they match, noting that we do not use ITS Wegman-Carter hashing for verification because we are only looking for undetected reconciliation failure; privacy amplification compresses the result before the key is saved. The entire communication transcript is authenticated using Wegman-Carter hashing, consuming 128 bits per direction. Additionally, we clip the number of bits consumed by error correction and authentication from the completed key to replenish the bit pool for one-time pad encryption and Wegman-Carter keying. 



Error correction and privacy amplification are steps that can have different implementations. For this system, three algorithms are implemented (two for error correction and one for privacy amplification):

\begin{enumerate}
    \item Cascade, an interactive reconciliation protocol, which we implemented from~\cite{brassard1994cascade}. It runs in rounds. Each round shuffles the key, cuts it into blocks, and compares block error parities; every block with mismatched parity is binary-searched to fix one error. A correction can flip the parity of earlier-round blocks, so it propagates backwards and often fixes further errors for free. The first-round block size is $\lceil 0.73 / e \rceil$ and doubles each round~\cite{martinezmateo2015demystifying}. The revealed bits are the exchanged parities (which are OTP encrypted).
    \item LDPC (low-density parity-check) reconciliation, a one-shot syndrome-coding scheme, for which we use the LDPC4QKD implementation \cite{ldpc4qkd} in fixed-rate mode. One user multiplies the key by a fixed sparse parity-check matrix to form a syndrome and sends it; the other recovers the key by belief propagation. We use fixed-rate codes at rates $1/2$ and $1/3$, and the revealed bits are the syndrome (OTP encrypted). Blocks that fail to decode are discarded by both sides, which occurs once $H(e)$ exceeds the code rate.
    \item Toeplitz privacy amplification, which we implemented from~\cite{krawczyk1994lfsr, bbcm1995generalized}. The reconciled key is multiplied by a random $m \times n$ Toeplitz matrix, compressing it from $n$ to $m = \lfloor n\,(1 - H(p)) \rfloor$ bits. The matrix is sent unencrypted; security rests on the universality of the hash family, not on keeping the matrix secret. Both sides perform the same operation.
\end{enumerate}

Authentication of the public channel is also required: without it, an adversary can mount an undetectable man-in-the-middle attack. We authenticate the classical channel with information-theoretic security using a Wegman-Carter construction~\cite{wegman1981new}. Rather than tagging each message, which would consume a fresh authentication key per message and scale with the (large) number of error-correction exchanges, we authenticate the entire round transcript once per direction, where a round means running the entire post-processing pipeline on input data. The transcript is bound to a session identifier, a round index, and a direction bit, so replayed or reflected transcripts fail verification, and a failed verification aborts the round and releases no keys. The Wegman-Carter key splits into a polynomial hash key $r$ and a one-time pad $s$, of which only $s$ must be fresh: $r$ is drawn from the initial pre-shared key and is recycled across rounds, while a distinct $s$ is drawn per direction each round, which preserves composable information-theoretic security on each successful verification, following Portmann~\cite{Portmann_2014}. On unsuccessful verification, $r$ is retired and rekeyed. Each round therefore costs one $128$-bit tag per direction, i.e.\ $256$ bits per round independent of the number of reconciliation messages, reserved from the round's own distilled output.


\subsection{Clavis III QKD}
\label{sec:methods:clavis}

\subsubsection{Protocol}
\label{sec:methods:clavis:protocol}

The Clavis III QKD system implements the Coherent One-Way (COW) protocol, in which information is encoded in the temporal positions of weak coherent optical pulses, arranged in bit-0, bit-1, and decoy pulse sequences. In this system, the transmitter (Clavis III-A) modulates and attenuates a continuous-wave (CW) laser to the single-photon level before sending the pulses through the quantum channel. At the receiver (Clavis III-B), one detector records the data used to generate the secret key, while a monitoring interferometer with a second detector monitors the coherence between successive pulses to detect potential eavesdropping attempts. The secret key is generated from the detection events at the data detector, whereas the monitoring detector is used to evaluate the phase coherence and ensure the security of the transmitted quantum states.

\subsubsection{Experiment}
\label{sec:methods:clavis:experiment}

The Clavis III system comprises two commercial units, a transmitter (Clavis III-A) and a receiver (Clavis III-B), deployed at the NRC laboratory in Ottawa to serve the LD 2b client delivery. The two units were connected by a duplex fibre patch cord of length 200 m: one fibre carried the quantum channel, transmitted unidirectionally from Clavis III-A to Clavis III-B. The other carried the classical channel, with a bidirectional wavelength-division multiplexer at each end, so that the fibre can be shared. The system was operated at a single configuration (default settings), and the resulting operating point is in \Cref{tab:cow}.

\subsubsection{Post-Processing}
\label{sec:methods:clavis:post-processing}

The Clavis III performs key distillation internally on an FPGA (field-programmable gate array) and delivers finished keys over its key-management interface, so unlike the twin-field keys, we do not post-process them ourselves. The pipeline is proprietary, and we describe it only at a high level \cite{clavis3}. It runs five hardware-based steps: 

\begin{enumerate}
    \item \textbf{Sifting}: discards unusable detections such as decoy sequences;
    \item \textbf{Reconciliation}: correct discrepancy between raw keys using an LDPC code, which also estimates the bit error rate;
    \item \textbf{Privacy Amplification}: compress the reconciled key using universal hashing over a family of Toeplitz matrices;
    \item \textbf{Authentication}: authenticate classical messages based on polynomial universal hashing with one-time pad encryption;
    \item \textbf{Storage}: keys are stored as 32-byte binary files with the matching UUIDs for identical files for both Clavis III-A and Clavis III-B.
\end{enumerate}

These are the same algorithm families as our own post-processing (\Cref{sec:methods:post-processing}), namely LDPC reconciliation and Toeplitz privacy amplification, but here they run in hardware and outside our control.

\subsection{Integration of DSKE with QKD}
\label{sec:methods:integration}

DSKE requires that every client receives pre-shared random data (PSRD) from every Security Hub over a secure channel (\Cref{sec:methods:dske:protocol}). A Local Distributor shortens each client-facing delivery to a regional link, which brings it within range of QKD. This section describes the QKD-secured delivery of PSRD and the computation of the rate at which QKD key material is converted into DSKE keys.

\subsubsection{PSRD Delivery over QKD}
\label{sec:methods:integration:psrd}

On a QKD-secured link, PSRD is delivered by one-time pad encryption keyed with QKD output. The Local Distributor and the client each already hold an identical set of QKD key files, produced by the QKD link and its post-processing (Described in \Cref{sec:methods:post-processing} for TFQKD and in \Cref{sec:methods:clavis:post-processing} for the Clavis III devices). Each file holds random bytes, carries a UUID name that is the same on both ends, and is used once.

To ship an $N$-byte PSRD file, the distributor draws $N$ bytes of key from these files, consuming one or more files in order and deleting each as it is read, and transmits the byte-wise XOR of the PSRD with this key. Alongside the ciphertext it sends metadata: the ordered list of key-file names and the total length. The metadata contains no key bytes, so it is public. The client reconstructs the identical key by reading the named files from its own copy, XORs to recover the PSRD, and deletes them. Both ends delete on use, so no key byte is reused, and the delivery is a one-time pad: it is information-theoretically secure and consumes exactly one QKD key byte per PSRD byte.



\subsubsection{From QKD Key Material to DSKE Keys}
\label{sec:methods:integration:accounting}

We now trace how much QKD key material one DSKE key costs. The secret sharing runs over $\mathrm{GF}(2^8)$ ($\mathrm{GF}$, meaning Galois Field), so one share element is one byte, while the authenticating hashes run over $\mathrm{GF}(2^{128})$, so one tag-key element is sixteen bytes. From the protocol description \cite{lin2023composable}, a DSKE key of $m$ bytes depletes each participating client-hub table by three parts: the secret $S^A$ of $m$ bytes; the secret-authenticating key $u^A$ of $3$ hash-field elements, i.e. $48$ bytes; and the message-tag key $v$ of $2$ hash-field elements, i.e. $32$ bytes. This is $m + 80$ bytes per table-per-key. With two hubs and two clients, four client-hub tables take part, so one key consumes $4(m+80)$ bytes of PSRD across the network.

Because delivery is a one-time pad (\Cref{sec:methods:integration:psrd}), each PSRD byte carried on a QKD link costs one QKD key byte, so QKD key material converts to PSRD, and hence to DSKE keys, at a fixed rate. On a single QKD-secured link carrying one client-hub table, one kilobyte of QKD key delivers one kilobyte of PSRD and supports

\begin{equation}
    \label{eq:keys-per-kb}
    \left\lfloor \frac{1024}{m+80} \right\rfloor \text{ DSKE keys per kilobyte.}
\end{equation}

For a 256-bit key, $m = 32$, so each table gives up $112$ bytes per key. One kilobyte of PSRD on a single QKD-secured link then supports $\lfloor 1024/112 \rfloor = 9$ keys, and $32/112 \approx 28.6\%$ of the delivered PSRD becomes key material, the rest being authentication overhead.

\subsection{Demonstration}
\label{sec:methods:demo}

To demonstrate the system end-to-end, two DSKE Clients hold an encrypted video call keyed by DSKE+QKD material. DSKE Alice runs in Toronto and DSKE Bob in Ottawa, so the call crosses roughly 350\,km of public internet between the two cities, well beyond a single-lab distance. The video chat application uses WebRTC, an open-source framework developed by Google that allows web browsers to communicate directly with each other, including audio and video transmission \cite{webrtc}. The WebRTC-based user-facing application runs in the browser, with a corresponding local server that manages the WireGuard \cite{wireguard} connection, as well as a central server responsible for establishing the connection between applications. The video call was run for about 10 minutes. Note that the DSKE system is agnostic to the end-user device, and could work for other VPNs/applications/hardware, as the DSKE Client exposes the standard ETSI 014 interface to retrieve keys \cite{etsi-qkd-014}.

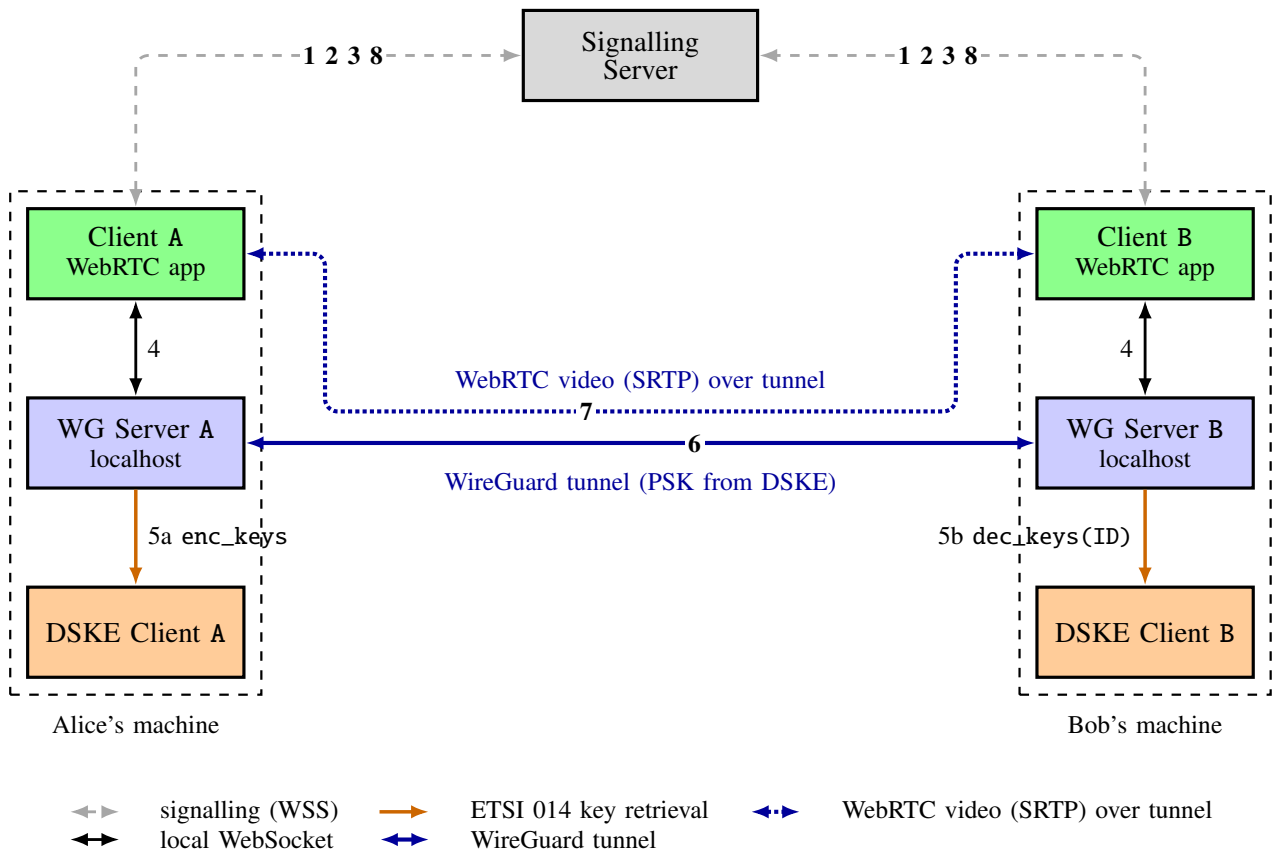
\begin{figure}[t]
    \centering
    \resizebox{\columnwidth}{!}{
        \begin{tikzpicture}[
  >={Latex[length=2.0mm]},
  app/.style={draw=black, line width=1pt, fill=green!45!white,
              minimum width=24mm, minimum height=10mm, align=center, font=\small},
  wgs/.style={draw=black, line width=1pt, fill=blue!20!white,
              minimum width=24mm, minimum height=10mm, align=center, font=\small},
  dskec/.style={draw=black, line width=1pt, fill=orange!40!white,
               minimum width=24mm, minimum height=10mm, align=center, font=\small},
  srv/.style={draw=black, line width=1pt, fill=black!15,
              minimum width=26mm, minimum height=10mm, align=center, font=\small},
  sig/.style={<->, gray!70, dashed, line width=0.9pt},
  loc/.style={<->, black, line width=0.9pt},
  etsi/.style={->, orange!80!black, line width=1.1pt},
  wg/.style={<->, blue!60!black, line width=1.3pt},
  lbl/.style={font=\footnotesize, text=black},
  num/.style={font=\footnotesize\bfseries, text=black, fill=white, inner sep=1pt},
]
\node[srv] (s) at (5.6,3.4) {Signalling\\[-1pt]Server};
\node[app]   (appA)  at (0,1.2)  {Client \texttt{A}\\[-1pt]\footnotesize WebRTC app};
\node[wgs]   (wgA)   at (0,-0.9) {WG Server \texttt{A}\\[-1pt]\footnotesize localhost};
\node[dskec] (dskeA) at (0,-3.0) {DSKE Client \texttt{A}};
\node[app]   (appB)  at (11.2,1.2)  {Client \texttt{B}\\[-1pt]\footnotesize WebRTC app};
\node[wgs]   (wgB)   at (11.2,-0.9) {WG Server \texttt{B}\\[-1pt]\footnotesize localhost};
\node[dskec] (dskeB) at (11.2,-3.0) {DSKE Client \texttt{B}};
\begin{scope}[on background layer]
  \node[draw=black, dashed, line width=0.7pt, inner sep=5pt, fit=(appA)(wgA)(dskeA)] (boxA) {};
  \node[draw=black, dashed, line width=0.7pt, inner sep=5pt, fit=(appB)(wgB)(dskeB)] (boxB) {};
\end{scope}
\node[lbl, below=1mm of boxA] {Alice's machine};
\node[lbl, below=1mm of boxB] {Bob's machine};
\draw[sig, rounded corners=4pt] (appA.north) |- (s.west);
\draw[sig, rounded corners=4pt] (appB.north) |- (s.east);
\node[num] at (2.3,3.4) {1 2 3 8};
\node[num] at (8.9,3.4) {1 2 3 8};
\draw[loc] (appA.south) -- (wgA.north) node[midway, right, lbl] {4};
\draw[loc] (appB.south) -- (wgB.north) node[midway, left,  lbl] {4};
\draw[etsi] (wgA.south) -- (dskeA.north)
  node[midway, right, lbl] {5a \texttt{enc\_keys}};
\draw[etsi] (wgB.south) -- (dskeB.north)
  node[midway, left,  lbl] {5b \texttt{dec\_keys(ID)}};
\draw[wg] (wgA.east) -- (wgB.west);
\node[num] at (6.2,-0.9) {6};
\node[lbl, text=blue!60!black] at (5.6,-1.35) {WireGuard tunnel (PSK from DSKE)};
\draw[wg, densely dotted, rounded corners=4pt]
  (appA.east) -- (2.1,1.2) -- (2.1,-0.55) -- (9.1,-0.55) -- (9.1,1.2) -- (appB.west);
\node[num] at (5.0,-0.55) {7};
\node[lbl, text=blue!60!black] at (5.6,-0.22) {WebRTC video (SRTP) over tunnel};
\matrix at (5.6,-4.7) [matrix of nodes, anchor=north,
  nodes={anchor=west, font=\footnotesize, inner ysep=1.2pt},
  column sep=2mm, row sep=0pt] {
  \tikz\draw[sig] (0,0)--(0.55,0); & signalling (WSS) &
  \tikz\draw[etsi] (0,0)--(0.55,0); & ETSI 014 key retrieval &
  \tikz\draw[wg, densely dotted] (0,0)--(0.55,0); & WebRTC video (SRTP) over tunnel \\
  \tikz\draw[loc] (0,0)--(0.55,0); & local WebSocket &
  \tikz\draw[wg] (0,0)--(0.55,0); & WireGuard tunnel & & \\
};
\end{tikzpicture}
    }
    \caption{WebRTC connection establishment. Each endpoint runs a WebRTC client, a local WireGuard server, and a DSKE Client with an ETSI 014 (KME) interface. \texttt{(1)}~Clients register with the signalling server over WSS. \texttt{(2)}~\texttt{A} adds \texttt{B} as a peer; \texttt{B} accepts. \texttt{(3)}~\texttt{A} requests a call; on acceptance the clients exchange WebRTC offers and ICE candidates via the signalling server. \texttt{(4)}~Each client configures its local WireGuard server. \texttt{(5)}~\texttt{A}'s WireGuard server fetches a PSK and key ID from its DSKE Client (\texttt{enc\_keys}); the ID is relayed to \texttt{B}, whose WireGuard server retrieves the same PSK (\texttt{dec\_keys}). \texttt{(6)}~The WireGuard tunnel is established. \texttt{(7)}~The call's SRTP traffic is routed through the tunnel. \texttt{(8)}~\texttt{A}'s WireGuard server periodically fetches a new key and relays its ID to \texttt{B}, rotating the PSK (default 30\,s).}
    \label{fig:ciphercall}
\end{figure}

The two clients connect over a WireGuard tunnel (\Cref{fig:ciphercall}). Each client registers with a signalling server, which assigns it an address on a private subnet and relays the WebRTC offer, answer, and connection candidates used to negotiate the call. The peer-to-peer traffic then runs through WireGuard, which is keyed with a pre-shared key in the standard way: the DSKE+QKD key material is supplied to WireGuard as its PSK, mixed into the tunnel's session keys, so the video stream is protected by keys that depend on the DSKE key. The video itself is carried by WebRTC inside the tunnel. During an active call the initiator rotates the PSK every $30$ seconds (see \Cref{sec:discussion} for a discussion on the key rotation interval), fetching fresh key material from DSKE and signalling the new key's identifier to the peer, which retrieves the same key; both ends restart WireGuard on the new PSK, and the media continues uninterrupted.

WireGuard protects the data channel with a symmetric cipher, ChaCha20-Poly1305, which like AES, expands a fixed-length key into a keystream of arbitrary length \cite{wireguard}. This is the important distinction from the one-time pad used to deliver PSRD: the pad consumes one key bit per data bit, whereas a symmetric cipher encrypts an unbounded amount of data under a single fixed-size key. A $256$-bit DSKE key therefore protects the entire video stream between rotations, so the key material the demo consumes is set by how often the key is rotated, not by the video bitrate.
}

\section{Data Availability Statement}
\label{sec:data_availability}

The raw TF-QKD bitstrings and data, as well as the Clavis III statistics, are not publicly available at this time but may be obtained from the authors upon request.

\section{Code Availability Statement}
\label{sec:code_availability}

The QKD post-processing software (error estimation, Cascade and LDPC reconciliation, Toeplitz privacy amplification, Wegman-Carter authentication) and the video-call application (including the WireGuard key-management layer) are not publicly available at this time but may be obtained from the authors upon request. 

The DSKE client and Security Hub implementations are proprietary to Quantum Bridge Technologies Inc. and are not publicly available. All quantitative DSKE results reported here (per-key PSRD consumption, derived key rates, and distributor supply estimates) follow analytically from \Cref{eq:keys-per-kb} and the protocol specification of~\cite{Lo2022, lin2023composable} and can be reproduced without that code.
\section*{Acknowledgements}

This work was supported by the National Research Council, under the High-Throughput and Secure-Networks program, under Grant No. HTSN-352: Distributed Symmetric Key Exchange Network (DSKE Net).

Besides, H.-K. Lo acknowledges funding support from CQT PI Core funding, National University of Singapore Start-up funding,and Provost's Chair Professor funding from NUS as well as NSERC Discovery Grant funding, CFI funding, ORF funding and CFI-OF funding. L. Qian acknowledges funding from the Canada Research Chair program (CRC-2022-00233), Canada Foundation for Innovation and Ontario Research Fund (CFI-IF-33415 and CFI-IF-43072), and Quantum Alliance Program (ALLRP 588333-23) with DRDC and General Dynamics as partners. 

We also thank members of the engineering team at Quantum Bridge, particularly Ramanan Sivaranjan, for their contributions and support for the work. 
\section{Author Contributions}
\label{sec:author_contributions}

Hoi-Kwong Lo, Li Qian, and Jeongwan Jin jointly supervised this project. Jacob Johannsson managed the project milestones and coordinated group discussions. Jacob Johannsson, Taleen Abraham, Jie Lin, and Hoi-Kwong Lo developed the QKD post-processing software. Jacob Johannsson and Taleen Abraham developed the video chat application. Jacob Johannsson, Taleen Abraham, and Jeongwan Jin deployed the Clavis III QKD system. Reem Mandil, Yen-An Shih, Abhay Verma, Li Qian, and Hoi-Kwong Lo built and simulated the TFQKD system. Quantum Bridge developed the DSKE software and the PSRD OTP application. Jacob Johannsson and Taleen Abraham deployed and managed the DSKE nodes. The demo was run by Jacob Johannsson, Taleen Abraham, and Jeongwan Jin. Jacob Johannsson, Reem Mandil, Jie Lin, Jeongwan Jin, Hoi-Kwong Lo, and Li Qian participated in the writing and revision of the manuscript.
\section{Competing Interests}
\label{sec:competing_interests}

Jacob Johannsson, Taleen Abraham, Jie Lin, and Hoi-Kwong Lo are affiliated with Quantum Bridge Technologies Inc., which develops the DSKE implementation used in this work. Hoi-Kwong Lo is a co-founder of Quantum Bridge that is commercializing DSKE, and is a named inventor on two patents relevant to this work. The first, "Key generation for use in secured communication" (inventors H.-K. Lo and M. Montagna), United States patent US11177950B2, granted 16 November 2021 and assigned to the Governing Council of the University of Toronto, covers the key-agreement protocol underlying DSKE. The second, "System and method for distribution of key generation data in a secure network" (inventors M. von Willich, M. Montagna, H.-K. Lo and P. O'Leary), United States patent US11991269B1, granted 21 May 2024, covers the Local Distributor architecture evaluated here. All other authors declare no competing interests.


\FloatBarrier

\bibliographystyle{IEEEtran}
\bibliography{references}

\end{document}